\documentclass[tightenlines,twocolumn,superscriptaddress,amssymb,nofootinbib,10pt]{revtex4-2}
\usepackage[utf8]{inputenc}
\usepackage{comment}
\usepackage{graphicx}
\usepackage{graphics}
\usepackage{amsmath, amssymb}
\usepackage{graphics,bm}
\usepackage{graphicx}
\usepackage{bbold}
\usepackage{slashed}
\usepackage{feynmf}
\usepackage{wrapfig}
\usepackage{hyperref}
\usepackage{cancel}
\usepackage[usenames]{color}  
\usepackage{natbib}
\usepackage{booktabs}
\hypersetup{
    colorlinks=true,
    linkcolor=blue,
    filecolor=magenta,      
    urlcolor=blue,
    pdftitle={Overleaf Example},
    pdfpagemode=FullScreen,
}

\newcommand{\be}{\begin{equation}}
\newcommand{\ee}{\end{equation}}

\newcommand{\bqa}{\begin{eqnarray}}
\newcommand{\eqa}{\end{eqnarray}}
\newcommand{\os}{\text{\tiny OS}}

\def\square{\vcenter{\vbox{\hrule height.4pt
          \hbox{\vrule width.4pt height4pt
          \kern4pt\vrule width.3pt}\hrule height.4pt}}}

\begin{document}

\title{From chiral quark effective theory to color superconductivity: Matching
onto the quark–meson–diquark model}

\author{Jens O. Andersen}
\email{jens.andersen@ntnu.no}
\affiliation{Department of Physics, Faculty of Natural Sciences,NTNU, 
Norwegian University of Science and Technology, H{\o}gskoleringen 5,
N-7491 Trondheim, Norway}

\date{\today}

\begin{abstract}
The Nambu-Jona-Lasinio (NJL) model is widely used as a low-energy effective model of QCD at finite temperature and density. The model is non-renormalizable in the sense that loop corrections generate ultraviolet divergences that cannot be removed by a redefinition of the parameters of the Lagrangian. 
The divergences are typically regulated by a hard cutoff, which gives
rise to cutoff artefacts, for example at finite baryon density in color-superconducting phases of QCD.
It is advantageous to consider the NJL Lagrangian as the first term in a systematic expansion of a low-energy chiral quark effective theory (NJL-EFT). 
This purely fermionic theory is valid between the hadronization scale 
$\Lambda_{\rm had}$ and the UV cutoff scale $\Lambda_{\rm UV}$, above which dynamical gluons and quarks propagate as active degrees of freedom.
At the scale $\Lambda_{\rm had}$, quark–antiquark and quark–quark correlations become resonant and must be bosonized into emergent mesonic and diquark degrees of freedom. Below this scale the system can be described by the renormalizable 
quark-meson diquark (QMD) model plus higher-order corrections. 
By matching the two theories at the hadronization scale and using the on-shell
renormalization scheme, we can express the current quark mass $m_0$
and the coupling four-quark and eight-quark couplings $G_4$ and $G_8$ 
in terms of experimental observables $m_{\sigma}$, $m_{\pi}$,
the pion decay constant $f_{\pi}$ and the 
vacuum constituent mass $m_q$. There is a one-to-one mapping of the 
diquark mass and the diquark couplings in the QMD model and the four-quark and
eight-quark couplings in NJL-EFT. Hadronization solves the cutoff artefacts
of the NJL model by generating kinetic term for the diquarks in the QMD
model that contains
the correct chemical potentials. The UV divergence is subsequently removed by
wave-function renormalization of the diquark field in the QMD effective potential.

\end{abstract}

\maketitle
\section{Introduction}
The NJL model~\cite{njl1,njl2} was originally introduced in nuclear physics to understand the origin of the nucleon mass, spontaneous symmetry breaking of chiral symmetry, and the appearance of light pions, interpreted as pseudo Goldstone bosons. Following the development of QCD in the 1970s, the fermion fields were
reinterpreted as quark fields~\cite{klev}. The NJL model shares a number of features with QCD, for example chiral symmetry breaking but it lacks quark confinement.  It respects the same chiral symmetry, but the color group $SU(N_c)$ is a global symmetry group and not a gauge symmetry due to the absence of gluons in the model.
The NJL model is non-renormalizable, meaning that divergences arising from loop calculations cannot be absorbed in a redefinition of the couplings and fields
in the NJL Lagrangian. In practice, divergences are regulated either by using 
a form factor or by introducing a hard cutoff $\Lambda$. The cutoff can be
three-dimensional or four-dimensional. Dimensional regularization, which
sets power divergences to zero, does not solve the issue, a logarithmic divergence
that cannot be removed remains. The bare quark mass $m_0$ and the four-quark coupling $G$ in the NJL Lagrangian together with the cutoff are fixed by matching to the constituent quark mass $M$, the pion mass $m_{\pi}$, and the pion decay constant $f_{\pi}$. 

QCD at finite baryon density is of great interest, mainly due to its relevance for
neutron-star physics, for example in mass-radius calculations and cooling simulations~\cite{baymrev}. The equation of state enters these calculations,
but deriving it directly from lattice QCD is hampered by the
so-called sign problem: The quark determinant is complex, which prevents standard
importance sampling methods from being used~\cite{sign}. Therefore, QCD practitioners have used
low-energy effective models to study QCD in extreme conditions for decades, and 
the NJL model has been used extensively to map out the phase diagram of QCD~\cite{frankie,buballarev,alfordrev,fukurev}.~\footnote{Lattice simulations can be performed at finite isospin chemical potential $\mu_I$. In this case, there is very good agreement between lattice QCD and NJL model calculations for e. g. the speed of sound $c_s$ as a function of $\mu_I$ over a large range of values~\cite{farias}.} 
There is a separate regularization issue when performing calculations
at finite baryon density in the color-superconducting (CSC)
phases of QCD as emphasized
in a recent paper~\cite{gholami}. Expanding the one-loop contribution to the thermodynamic potential, it turns out that there is a medium-dependent divergence proportional to $\mu^2\Delta^2\ln\Lambda$, where $\mu$ is the chemical potential of the relevant diquarks, $\Delta$ is the corresponding diquark condensate,
and $\Lambda$ is the three-dimensional cutoff. 
This divergence gives rise to additional cutoff artifacts in the CSC phases:
After the onset of diquark condensation, the condensates initially rise as a function of baryon chemical potential. However, for a quark chemical potential in the 400-500 MeV range, depending on model details, the condensates turn around and decrease. This is not merely a technical detail; in fact, a chemical potential
in this range is what is expected in the densest compact stars.
A solution to the problem was recently given in Ref.~\cite{gholami}. The authors
use the ideas of renormalization group (RG) consistency of the effective action
developed in Ref.~\cite{braun2}.
The medium-dependent divergences are eliminated by adding appropriate counterterms
to the NJL Lagrangian. Note that by construction, their additional
terms vanish for vanishing chemical potentials. This means that regularization and
vacuum physics are unaltered.
In this way, the authors obtain a description of the CSC phases 
for three flavors without the
above-mentioned artifacts.  The RG-improvement of the NJL model has consequences
for the phase diagram. For example, the phase diagram qualitatively changes.
from a uSC-type melting of the CFL phase for conventional cutoff regularization to a dSC-type melting pattern in the RG consistent scheme~\cite{gholami}.
\footnote{These phases are characterized by nonzero condensates $\Delta_{ud}$ and $\Delta_{ds}$,
and $\Delta_{ud}$ and $\Delta_{us}$, respectively.}

In analogy with Fermi's theory of weak interactions, the NJL model can be considered as the first term in a simultaneous operator and derivative expansion in inverse powers of the breakdown scale $\Lambda_{\rm UV}$ of an effective field theory which has limited range of validity. The former is called weak effective theory (WEFT)
and describes weak interactions below the electroweak scale $M_W\sim80$ MeV~\cite{manohar,weft1,weft2}.
At low energy, it is matched onto weak chiral perturbation theory (W$\chi$PT) at the confinement scale $\Lambda_{\rm QCD}$. 
We shall refer to the effective field theory that generalized the NJL model as 
NJL-EFT. The idea is that the strong interactions for the light quarks ($u,d$ or $u,d,s$) can be described by an chiral quark effective field theory containing
local multi-quark interactions. The NJL-EFT also has a limited range of validity.
The domain of validity is bounded by an infrared breakdown scale $\Lambda_{\rm IR}=\Lambda_{\rm had}$ and an ultraviolet breakdown scale $\Lambda_{\rm UV}=\Lambda_{\rm EFT}$.
The infrared scale is given by the scale at which the quark scattering amplitudes become resonant, which signals the formation of bound states, in the present case sigma, pions, and diquarks. At this scale, the NJL-EFT is matched onto the quark-meson-diquark (QMD) model~\cite{smekal,braun2,braun1,us,us2,bjs,stoll,renne}, 
using the condition that the wave-function renormalization factors 
of the composite fields vanish, 
$Z_{\phi}(\Lambda_{\rm had})=0$~\cite{vinbjerg}. At
the ultraviolet breakdown scale $\Lambda_{\rm EFT}$, the gluon and vector-
meson dynamics can no longer be replaced by point-like
contact interactions. 
Dynamical chiral symmetry breaking generates a constituent quark mass of 
approximately $300$ MeV, suggesting that $\Lambda_{\rm had}\approx600$ MeV.
Similarly, the lightest vector meson is the $\rho$-meson with a mass of $m_{\rho}=770$ MeV, so it is a narrow window. Keeping the lightest vector mesons, 
the ultraviolet breakdown scale can be pushed to $900-1000$ MeV.

This is essentially the picture that has emerged from applications of the functional renormalization group (FRG)~\cite{wett,tetrad,pawfund,giesrev} to QCD. 
In first-principles functional renormalization group studies of QCD, the effective action is initialized at a perturbative ultraviolet scale 
with fundamental quarks and gluons alone~\cite{mitter,fister}. As momentum shells are integrated out toward lower scales, two-gluon exchange box diagrams dynamically generate four-quark and higher multi-quark interactions.
Around the hadronization scale, gluons decouple due to the non-perturbative infrared gluon mass gap, leaving an effective multi-quark NJL-type theory whose resonant channels are then bosonized into propagating mesons and diquarks via dynamical hadronization~\cite{gies1,gies2,braunrg,emergent}.
Although the dynamical hadronization machinery is active at every scale from the UV down to infrared, its dominant contribution is from a narrow window around
the hadronization scale.
In a series of complementary papers~\cite{braun11,braun22,braun3}, Braun et al. studied the renormalization group
flow of the ten Fierz-complete four-quark couplings without dynamical hadronization and neglecting eight-quark operators. In the vacuum and at low baryon density, they showed that the scalar-pseudoscalar channel reaches resonance first. On the other hand, at large baryon chemical potential, the 
scalar color-antitriplet diquark channel 
first becomes resonant, triggering diquark condensation and the appearance of the
2SC phase, where two of the three colors participate in pairing.
Moreover, they found that omitting some of the sub-leading channels affects
the resulting phase diagram quantitatively.

In the present paper, we apply these effective-field theory  
ideas to two-flavor QCD. An important difference 
is that the FRG approach use dynamical hadronization, while
we have a single matching scale in the spirit of the EFT program~\cite{steve,georgi,lepage,manohar}. We construct the terms in the
Lagrangian of the NJL effective theory based on chiral symmetry
and other relevant symmetries.
The couplings of NJL-EFT or the Wilson coefficients are determined
by solving the classical algebraic equations of motion in QMD, substituting back the results into ${\cal L}_{\rm QMD}$, and comparing it term by term
 with ${\cal L}_{\rm NJL-EFT}$.
The running masses and couplings in the meson sector of the
QMD model are expressed in terms of vacuum masses and the pion decay
constant by combining the on-shell and $\overline{\rm MS}$ renormalization schemes. The parameters are then run from the infrared to the hadronization scale.
Having matched the QMD parameters with the Wilson coefficients of the NJL-EFT, 
we can parameterize the four-quark and eight-quark 
coefficients at the scale $\Lambda_{\rm had}$
in terms of the vacuum masses and the pion decay constant.
In the diquark sector, the three Wilson coefficients can be mapped uniquely onto
the diquark mass and the diquark couplings of the QMD model.
The paper is organized as follows. In the next section, we discuss the
NJL-EFT and QMD symmetries and Lagrangians. In Section III, we perform the
matching of their coefficients at the hadronization scale and in Section IV,
we present and discuss our numerical results.

\section{NJL effective field theory and the quark-meson-diquark model}
In this section, we briefly discuss the NJL model and the construction of
the NJL-EFT. For simplicity, we discuss two flavors. The degrees of freedom are the $u$ and the $d$ quarks. They carry color and can be organized in a flavor doublet and a color triplet. In the chiral limit, the symmetry group is $SU(2)_L\times SU(2)_R\times U(1)_B$. If we include nonzero quark masses, the chiral symmetry group is reduced to $SU(2)_V$. Finally, since the gluons are integrated out at the scale $\Lambda_{\rm EFT}$, the $SU(3)_c$ color symmetry is global. 
The standard NJL model Lagrangian with a nonzero current quark mass
$m_0$ is~\cite{buballarev} 
\begin{eqnarray}
{\cal L}&=&\bar{\psi}(i\partial\!\!\!/-m_0)\psi+{c_4\over\Lambda_{\rm EFT}^2}\left[(\bar{\psi}\psi)^2
+(\bar{\psi}i\gamma^5\tau_a\psi)^2
\right]\;,
\label{lonjl}
\end{eqnarray}
where we have introduced the dimensionless coupling or Wilson coefficient $c_4$,  
and the EFT breakdown scale
$\Lambda_{\rm EFT}$. The dimensionful NJL model four-quark coupling is then $G_S=c_4\Lambda^{-2}_{\rm EFT}$.
The generic form of the effective Lagrangian is~\cite{steve}
\begin{eqnarray}
{\cal L}&=&\bar{\psi}(i\partial\!\!\!/-m_0)\psi
+
{\cal L}_6+
{\cal L}_8+...
\label{expl}
\end{eqnarray}
where ${\cal L}_n$ contains all chirally invariant operators of canonical dimension 
$n$. The Lagrangian ${\cal L}_6$ is then given by the second term in Eq.~(\ref{lonjl}).

Following the EFT program, the terms in ${\cal L}_8...$ consist of all the terms that satisfy the symmetries at low energy, here it is chiral symmetry and Lorentz invariance, etc. In analogy to e. g. $\chi$PT~\cite{gasser1,gasser2}, it is advantageous to identify the basic building block used to construct higher-order terms in the Lagrangian. In the present case
it is the matrix $\Sigma$ defined as
~\footnote{We note that the entries of $\Sigma$ have a mass dimension three, whereas in $\chi$PT, $\Sigma$ is the exponential of the meson fields divided by $f_{\pi}$, i. e. it is dimensionless.}
\begin{eqnarray}
\Sigma&=&
\left(
\begin{array}{cc}
\bar{u}_Ru_L&\bar{d}_Ru_L\\
\bar{u}_Rd_L&\bar{d}_Rd_L
\end{array}\right)\;,
\label{sigmadef}
\end{eqnarray}
which is bilinear in the left-handed and right-handed quark fields.
The transformation law for $\Sigma$
under $SU(2)_L\times SU(2)_R$ is
\begin{eqnarray}
\label{trafo}
\Sigma&\rightarrow&L\Sigma R^{\dagger}\;.    
\end{eqnarray}
The interaction term in Eq.~(\ref{lonjl}) is then given by 
$\langle\Sigma^{\dagger}\Sigma\rangle$, where $\langle A\rangle$ is the
is the trace of the matrix $A$. It follows immediately from Eq.~(\ref{trafo})
that this term is invariant under the chiral group.
We note in passing that if we would have included the chiral partners
$\eta$ and $\vec{a}$, i. e. have full $U(2)_L\times U(2)_R$ symmetry,
there is an extra term in the NJL Lagrangian
\begin{eqnarray}
{\cal L}_6^{\prime}&=&{c_4^{\prime}\over\Lambda_{\rm UV}^2}
\left[
(\bar{\psi}\tau_a\psi)^2
+(\bar{\psi}i\gamma^5\psi)^2
\right]\;,
\end{eqnarray}
where $c_4^{\prime}=G^{\prime}\Lambda_{\rm UV}^2$. 
$c_4^{\prime}=0$ corresponds to maximal $U(1)_A$ breaking.
Examples of higher-order terms in the Lagrangian~(\ref{expl}) are
\begin{eqnarray}
\label{deri}
{\cal L}_8&\sim&
\langle
\partial_{\mu}\Sigma^{\dagger}\partial^{\mu}\Sigma
\rangle
\;,
\\
{\cal L}_{12}&\sim&
\langle\Sigma^{\dagger}\Sigma\rangle^2
\;,\\
{\cal L}_{18}&\sim&
\langle\Sigma^{\dagger}\Sigma\rangle^3
\;.
\end{eqnarray}
The coefficients of
derivative interactions such as Eq.~(\ref{deri}) vanish at the 
matching scale since we
assume the mesons are not propagating fields at $\Lambda_{\rm hadro}$.
The contact interactions are
\begin{eqnarray}
\label{c8}
{\cal L}_{12}&=&{c_{8}\over\Lambda^8_{\rm EFT}}[(\bar{\psi}\psi)^2
+(\bar{\psi}i\gamma^5\tau_a\psi)^2]^2\;,\\
{\cal L}_{18}&=&{c_{12}\over\Lambda^{14}_{\rm EFT}}[(\bar{\psi}\psi)^2
+(\bar{\psi}i\gamma^5\tau_a\psi)^2]^3\;,
\end{eqnarray}
where $c_{8}$, and $c_{12}$ are dimensionless couplings.
Instead of using dimensionless couplings, we introduce the dimensionful 
$G_8$ and $G_{12}$ via
$c_{8}=G_8\Lambda^8_{\rm UV}$, and
$c_{12}=G_{12}\Lambda^{12}_{\rm UV}$, where the index denotes the number of quark field, rather than the dimensionality of the operator.

So far we have neglected the current quark mass in NJL-EFT, however, it is
straightforward to include the relevant operators
in a low-energy expansion.
The quark mass matrix is denoted by $m_0={\rm diag}(m_u,m_d)$. In analogy to
chiral perturbation theory~\cite{gasser1,gasser2}, the quark mass matrix is promoted to a spurion or auxiliary field ${\cal M}$.
Under the chiral group, the spurion transforms as
\begin{eqnarray}
{\cal M}&\rightarrow&L{\cal M}R^{\dagger}\;.    
\label{spur}
\end{eqnarray}
This formally restores the chiral symmetry, and
from Eq.~(\ref{spur}) it is straightforward to construct terms that are invariant under $SU(2)_L\times SU(2)_R$. The leading term is
\begin{eqnarray}
\label{spur2}
\langle{\cal M}^{\dagger}\Sigma+\Sigma^{\dagger}{\cal M}\rangle&=&m_u\bar{u}u+m_d\bar{d}d\;.    
\end{eqnarray}
Of course, the operator in Eq.~(\ref{spur2}) does not transform according to
Eq.~(\ref{spur}) once the spurion takes on the constant value ${\cal M}={\rm diag}(m_u,m_d)$.
However, it allows the systematic construction of all the symmetry-breaking terms,
and Eqs.~(\ref{spur})--(\ref{spur2}) illustrate this idea.
Higher-order operators can be constructed along these lines, for example, the 
product $\langle\Sigma^{\dagger}\Sigma\rangle\langle{\cal M}^{\dagger}\Sigma+\Sigma^{\dagger}{\cal M}\rangle$.

To extend the effective quark description into the color-superconducting regime at finite baryon density, we supplement the scalar--pseudoscalar meson interactions with symmetry-allowed four- and eight-quark operators in the color-antitriplet  diquark channels. The building block is the composite operator
\begin{equation}
\bar{\psi}_b^C i\gamma^5 \tau_2 \epsilon_{abc}\psi_c\;,
\end{equation}
where $\psi^C = C\bar{\psi}^T$ is the charge-conjugate quark spinor, 
$C=i\gamma^2\gamma^0$,
$\tau_2$ is the antisymmetric Pauli matrix in flavor space, and $\epsilon_{abc}$ is the Levi-Civita tensor in color space. Including eight-diquark operators, the
additional terms in the Lagrangian are~\footnote{The four-diquark operator with two derivatives has been eliminated using the equation of motion.}
\begin{eqnarray}
\mathcal{L} &= &
G_D \left(\bar{\psi}_b^Ci \gamma^5 \tau_2 \epsilon_{abc}\psi_c\right)^\dagger \left(\bar{\psi}_b^Ci \gamma^5 \tau_2 \epsilon_{abc}\psi_c\right) \nonumber \\
\nonumber
&& + G_{8SD} \left[ (\bar{\psi}\psi)^2 + (\bar{\psi}i\gamma5\vec{\tau}\psi)^2 \right] \left(\bar{\psi}_b^C i\gamma^5 \tau_2 \epsilon_{abc}\psi_c\right)^\dagger 
\\ && \times\nonumber
\left(\bar{\psi}_b^Ci \gamma^5 \tau_2 \epsilon_{abc}\psi_c\right) \nonumber \\
&& + G_{8D} \left[ \left(\bar{\psi}_b^Ci \gamma^5 \tau_2 \epsilon_{abc}\psi_c\right)^\dagger \left(\bar{\psi}_b^Ci \gamma^5 \tau_2 \epsilon_{abc}\psi_c\right) \right]^2\;,
\label{extri}
\end{eqnarray}
where $G_D=c_4^d\Lambda_{\rm EFT}^{2}$, $G_{8SD}=c_{8SD}\Lambda^{8}_{\rm EFT}$,
and $G_{8D}=c_{8D}\Lambda^{8}_{\rm EFT}$.
Here, $G_D$ denotes the attractive four-quark pairing coupling that drives Cooper-pair condensation in the 2SC phase. At eight-quark order, the mixed meson--diquark portal coupling $G_{8SD}$ mediates the competition between the chiral and diquark condensates across the chiral-to-2SC transition, while the pure diquark self-interaction $G_{8D}$ regulates the growth of the superconducting gap and stiffens the equation of state at high quark chemical potentials.
The NJL-EFT Lagrangian ${\cal L}_{\rm NJL-EFT}$
that we use below, includes four-quark and eight-quark
interactions, but no higher-order interactions. It is then given by the sum
of Eq.~(\ref{lonjl}),~(\ref{c8}),~(\ref{spur2}) and~(\ref{extri}).

The operators are organized by naive dimensional analysis in inverse powers of the ultraviolet breakdown scale $\Lambda_{\text{EFT}}$ and the chiral spurion ratio $m_q/\Lambda_{\text{UV}} \ll 1$. Assigning each strong-coupling quark bilinear 
a weight $\sim1/\Lambda_{\text{UV}}^2$, the 
the  four-quark, eight-quark, and twelve-quark couplings scale as $\Lambda_{\text{UV}}^{-2}$, $\Lambda_{\text{UV}}^{-8}$, and $\Lambda_{\text{UV}}^{-14}$, respectively, as indicated above. Near the hadronization scale 
$\Lambda_{\text{had}}$, however, resonant condensation promotes eight-quark operator to the same order as the four-quark terms in the bosonized theory, where it is  mapped onto the marginal quartic coupling required to absorb one-quark-loop UV divergences. 
By contrast, the twelve-quark interaction maps onto an irrelevant sextic term needed only to guarantee global vacuum stability when the quartic term is negative. 
Finally, explicit chiral symmetry breaking is truncated at leading order 
$\mathcal{O}(m_0)$, omitting cubic spurion operators suppressed by $m_0(\Lambda_{\text{had}})/\Lambda_{\text{UV}}$.

Next,we discuss the quark-meson-diquark model very briefly and refer to
Refs.~\cite{us} for details.
Since only the $(\bar{\psi}\psi)^2+(i\bar{\psi}\gamma^5\tau_a\psi)^2$
is included on the NJL-EFT side, the degrees of freedom are the sigma, the three light pions, and the diquarks. Again, it is useful to identify the basic building
blocks that are used to construct the QMD Lagrangian. The mesons are organized
in a $2\times2$ matrix in analogy with Eq.~(\ref{sigmadef}),
\begin{eqnarray}
\Sigma&=&{1\over2}
\left(
\begin{array}{cc}
\sigma+i\pi_3&\sqrt{2}\pi^{+}\\
\sqrt{2}\pi^-&\sigma-i\pi_3
\end{array}\right)\;,
\label{sigmadef}
\end{eqnarray}
and  also transforms according to Eq.~(\ref{trafo}) under the chiral group.
Thus, powers of $\langle\Sigma^{\dagger}\Sigma\rangle$ are invariant.
For two flavors, we note that $\langle(\Sigma^{\dagger}\Sigma)^2\rangle={1\over2}\langle\Sigma^{\dagger}\Sigma\rangle^2$ as a result of the Cayley–Hamilton theorem. Thus, there is only one quartic invariant.
The diquarks form a color antipriplet, $\Delta=(\Delta^1,\Delta^2,\Delta^3)$, where the superscript is a color index. $\Delta$ is also a singlet under $SU(2)_L\times SU(2)_R$~\cite{shovkovyrev}. Thus, invariants are powers of 
$\Delta^{\dagger}\Delta$.
Finally, products of invariants from each sector are also invariants, for example
$\langle\Sigma^{\dagger}\Sigma\rangle(\Delta^{\dagger}{\Delta})$.
Given the transformation of $\Sigma$ and the quark fields, it is
clear that the term $\bar{\psi}_L\Sigma\psi_R+\bar{\psi}_R\Sigma^{\dagger}\psi_L$
is invariant under the chiral group. This is the usual Yuwaka-type interaction.
Explicit symmetry-breaking terms can again be constructed by introducing spurions.
It is also of the form Eq.~(\ref{spur2}), which in the isospin limit reduces
to $\langle{\cal M}^{\dagger}\Sigma+\Sigma^{\dagger}{\cal M}\rangle=c\sigma$\;, 
where $h$ is a constant. The QMD Lagrangian can then be written as
\begin{eqnarray}
\nonumber
{\cal L}_{\rm QMD}&=&\bar{\psi}i\partial\!\!\!/\psi
-g\bar{\psi}(\sigma+i\tau_a\gamma^5\pi_a)\psi
+{1\over2}Z_{\sigma}\left[\partial_{\mu}\sigma)(\partial^{\mu}{\sigma})\right.
\\ &&
\nonumber
\left.
+{1\over2}Z_{\pi}(\partial_{\mu}\pi_a)(\partial^{\mu}\pi_a)\right]
-{1\over2}m^2\left[\sigma^2+\pi_a^2\right]+h\sigma
\\ && \nonumber
+{1\over2}Z_{\Delta}(\partial_{\mu}\Delta)^{\dagger}(\partial^{\mu}\Delta)
-m_{\Delta}^2\Delta^{\dagger}\Delta
\nonumber
-{\lambda\over24}\left[\sigma^2+\pi_a^2\right]^2
\\ &&
-{\lambda_{\Delta}\over6}(\Delta^{\dagger}\Delta)^2
-{\lambda_3\over12}\left[\sigma^2+\pi_a^2\right](\Delta^{\dagger}\Delta)^2
+...
\label{hsqmd}
\end{eqnarray}
where the ellipses indicate higher-order non-renormalizable terms. An example
is $\langle\Sigma^{\dagger}\Sigma\rangle^3$ which corresponds to a twelve-quark
interaction on the NJL-EFT side.
Note that we have written the Lagrangian with non-canonical normalization.
$Z_{\pi,\Delta}=0$ is the so-called auxiliary limit, in which the fields are not propagating.

\section{Matching at the hadronic scale and scale-dependent parameters}

To connect the NJL-EFT($\mathcal{L}_{\text{NJL-EFT}}$) to the renormalizable QMD model ($\mathcal{L}_{\text{QMD}}$), we perform an exact matching at the hadronization scale $\Lambda = \Lambda_{\rm had}$ by imposing the compositeness boundary conditions 
\begin{equation}
Z_\pi(\Lambda_{\rm had}) = 0\;, \qquad Z_\Delta(\Lambda_{\rm had}) = 0\;,
\label{eq:compositeness_bc}
\end{equation}
where the wavefunction renormalization factors were calculated in~\cite{us} 
\begin{eqnarray}
Z_\pi(\Lambda) &=& 1 - \frac{12 g_0^2}{(4\pi)^2}\left[\ln\!\left(\frac{\Lambda^2}{m_q^2}\right) + F(m_\pi^2) + m_\pi^2 F'(m_\pi^2)\right] 
\;, \\
Z_\Delta(\Lambda) &=& 1 - \frac{4 g_{\Delta,0}^2}{(4\pi)^2}\left[\ln\!\left(\frac{\Lambda^2}{m_q^2}\right) + F(M_\Delta^2) + M_\Delta^2 F'(M_\Delta^2)\right]\;.
\end{eqnarray}
Here $g_0=g(\Lambda_0)$ and $g_{\Delta,0}=g_{\Delta}(\Lambda_0)$, $\Lambda_0$
is the reference scala defined by $Z_{\pi}(\Lambda_0)=1$ and 
the function $F(p^2)$ is defined as~\cite{us}
\begin{equation}
F(p^2) = -\int_0^1 dx \, \ln\!\left[ 1 - x(1-x)\frac{p^2}{m_q^2}  \right]\;.
\end{equation}
Because the wavefunction renormalization factors vanish at $\Lambda = \Lambda_{\rm had}$, the bosonic kinetic terms 
$\frac{1}{2}Z_\pi(\partial_\mu\phi)(\partial^\mu\phi)$ 
and $Z_\Delta (\partial_\mu\Delta_a)^{\dagger}(\partial^\mu\Delta_a)$ 
drop out completely, reducing $\mathcal{L}_{\text{QMD}}(\Lambda_{\rm had})$ to a purely algebraic functional of the non-propagating auxiliary fields $\phi = (\sigma, \vec{\pi})$ and $\Delta^a$.
Their functional integral at $\Lambda = \Lambda_{\rm had}$, can be evaluated exactly by solving their classical algebraic equations of motion, $\partial \mathcal{L}_{\text{QMD}}/\partial \sigma = \partial \mathcal{L}_{\text{QMD}}/\partial \vec{\pi} = \partial \mathcal{L}_{\text{QMD}}/\partial \Delta_a^\dagger = 0$, order by order in the fermion bilinears. Expanding up to $\mathcal{O}(\psi^8)$ in the effective Lagrangian, the leading auxiliary solutions read
\begin{align}
\sigma^{(0)} &= \frac{h - g(\bar{\psi}\psi)}{m^2}\;, \qquad \vec{\pi}^{(0)} = -\frac{g(\bar{\psi}i\gamma^5\vec{\tau}\psi)}{m^2}\;, \nonumber \\
\Delta_a^{(0)} &= -\frac{g_\Delta}{2m_\Delta^2}\bigl(\psi^C_ bi\gamma^5\tau_2\epsilon_{abc} \psi_c\bigr)\;,
\label{eq:aux_eom_solutions}
\end{align}
where all running parameters are evaluated at $\Lambda = \Lambda_{\rm had}$. Substituting Eq.~\eqref{eq:aux_eom_solutions} back into ${\cal L}_{\rm QMD}$
eliminates all bosonic fields via an exact Hubbard--Stratonovich transformation and yields a purely fermionic Lagrangian built from the scalar--pseudoscalar meson operator $(\bar{\psi}\psi)^2 + (\bar{\psi}i\gamma5\vec{\tau}\psi)^2$ and the scalar color-antitriplet diquark operator $(\bar{\psi}^C_bi\gamma^5\tau_2\epsilon_{abc}{\psi}_c)(\bar{\psi}_b^C i\gamma^5\tau_2\epsilon_{abc}\psi_c)$.
Comparing operator coefficients directly against $\mathcal{L}_{\text{NJL-EFT}}$,
we obtain
\begin{eqnarray} 
m_{\text{0}}(\Lambda_{\rm had}) &=& \frac{h(\Lambda_{\rm had})\,g(\Lambda_{\rm had})}{m^2(\Lambda_{\rm had})}\;, 
\label{eq:match_m0} \\
G_S(\Lambda_{\rm had}) &=& \frac{g^2(\Lambda_{\rm had})}{2m^2(\Lambda_{\rm had})}\;, 
\label{eq:match_GS} \\
G_D(\Lambda_{\rm had}) &=& \frac{g_\Delta^2(\Lambda_{\rm had})}{4m_\Delta^2(\Lambda_{\rm had})}\;, 
\label{eq:match_GD} \\
G_8(\Lambda_{\rm had}) &=& -\frac{\lambda(\Lambda_{\rm had})}{24}\left[\frac{g(\Lambda_{\rm had})}{m^2(\Lambda_{\rm had})}\right]^4\;, 
\label{eq:match_G8} \\
G_{8D}(\Lambda_{\rm had}) &=& -\frac{\lambda_\Delta(\Lambda_{\rm had})}{6}\left[\frac{g_\Delta(\Lambda_{\rm had})}{m_\Delta^2(\Lambda_{\rm had})}\right]^4
\label{eq:match_G8D} \\
\nonumber
G_{8SD}(\Lambda_{\rm had}) &=& -\frac{\lambda_3(\Lambda_{\rm had})}{12}\left[\frac{g(\Lambda_{\rm had})}{m^2(\Lambda_{\rm had})}\right]^2\left[\frac{g_\Delta(\Lambda_{\rm had})}{m_\Delta^2(\Lambda_{\rm had})}\right]^2\;.
\\ &&
\label{eq:match_G8SD}
\end{eqnarray}
Note that the running masses and couplings in the QMD model all diverge at the
hadronization scale since we have imposed 
$Z_{\pi}(\Lambda_{\rm had})=Z_{\sigma}(\Lambda_{\rm had})=Z_{\Delta}(\Lambda_{\rm had})=0$. However, the Wilson coefficients in the NJL-EFT are perfectly finite
since they are defined as the ratios above in the limit 
$\Lambda\rightarrow\Lambda_{\rm had}$. 
The solutions to the renormalization group equations for the running parameters
in the QMD model is then used to evaluate these ratios 
at a reference scale $\Lambda_0$ defined by $Z_{\pi}(\Lambda_0)=1$. 
This yields
\begin{eqnarray}
    m_{\text{0}}(\Lambda_{\rm had}) &=& \frac{h_0\,g_0}{m_0^2}\;, \\
\label{gss}
G_S(\Lambda_{\rm had}) &=& \frac{g_0^2}{2 m_0^2}\;, \\
\label{gdd}
G_D(\Lambda_{\rm had}) &=& \frac{g_{\Delta,0}^2}{4 m_{\Delta,0}^2}\;, \\
G_8(\Lambda_{\rm had}) &=& -\frac{1}{24}\bigl(\lambda_0 - 6 g_0^2\bigr)\left[\frac{g_0}{m_0^2}\right]^4\;, \\
\label{eq:match_G8D1}
G_{8\Delta}(\Lambda_{\rm had}) &=& -\frac{1}{6}\left(\lambda_{\Delta,0} - \frac{3}{2} g_{\Delta,0}^2\right)\left[\frac{g_{\Delta,0}}{m_{\Delta,0}^2}\right]^4 , \\
G_{8S\Delta}(\Lambda_{\rm had}) &=& -\frac{1}{12}\bigl(\lambda_{3,0} - 8 g_{\Delta,0}^2\bigr)\left[\frac{g_0}{m_0^2}\right]^2\left[\frac{g_{\Delta,0}}{m_{\Delta,0}^2}\right]^2\;,
\label{eq:match_G8SD1}
\end{eqnarray}    
where the subscript zero indicates that the running parameters are evaluated
at the scale $\Lambda_0$.
Combining the $\overline{\rm MS}$ and on-shell (OS) renormalization schemes,
we can express the parameters $m_0^2$, $\lambda_0$, $g_0$, and $h_0$
in terms of $m_{\sigma}$, $m_{\pi}$, $m_q$, and $f_{\pi}$.
This implies that $m_{\rm 0}$, $G$, and $G_8$ are written entirely
in terms of physical quantities,
\begin{widetext}
\begin{eqnarray}
m_0^2 &=& \frac{3m_\pi^2 - m_\sigma^2}{2} + \frac{6 m_q^2 (m_\sigma^2 - 4m_q^2)}{(4\pi)^2 f_\pi^2}\Bigl[F(m_\sigma^2) - F(m_\pi^2) - m_\pi^2 F'(m_\pi^2)\Bigr] \nonumber \\
&&\quad - \frac{12 m_q^2}{(4\pi)^2 f_\pi^2}\Bigl[(m_\pi^2 - 4m_q^2)F(m_\pi^2) + 2m_q^2\bigl(1 - F(m_\pi^2) - m_\pi^2 F'(m_\pi^2)\bigr)\Bigr]\; , \\
\lambda_0 &=& \frac{3(m_\sigma^2 - m_\pi^2)}{f_\pi^2} - \frac{36 m_q^2 (m_\sigma^2 - 4m_q^2)}{(4\pi)^2 f_\pi^4}\Bigl[F(m_\sigma^2) - F(m_\pi^2) - m_\pi^2 F'(m_\pi^2)\Bigr] \;, \\
g_0 &=& \frac{m_q}{f_\pi}\;, \\
h_0&=&m_\pi^2f_{\pi}\left[1-{12m_q^2\over(4\pi)^2f_{\pi}^2}m_{\pi}^2F^{\prime}(m_{\pi}^2)\right]\;.
\end{eqnarray}
In the diquark sector, we do not have this information and the parameters
$m_{\Delta,0}^2$, $g_{\Delta,0}$, $\lambda_{3,0}$, and $\lambda_{\Delta,0}$
are therefore undetermined. The diquark mass parameter can be expressed
\begin{eqnarray}
m_{\Delta,0}^2 &=& M_\Delta^2 - \frac{\lambda_{3,0}}{12}f_\pi^2 - \frac{4 g_{\Delta,0}^2}{(4\pi)^2}\Bigl[(M_\Delta^2 - 4m_q^2)F(M_\Delta^2) + 2m_q^2\bigl(1 - F(m_\pi^2) - m_\pi^2 F'(m_\pi^2)\bigr)\Bigr]\;.    
\label{mddet}
\end{eqnarray}
\end{widetext}
Moreover, the diquark coupling $g_{\Delta,0}$ 
can be expressed in terms of the hadronization scale and the diquark mass
$M_{\Delta}^2$ by using compositeness condition $Z_{\Delta}(\Lambda_{\rm had})=0$.
This yields
\begin{equation}
\label{gddet}
g_{\Delta,0}^2 = \frac{(4\pi)^2}{2\ln(\Lambda_{\text{had}}^2 / m_q^2) + F(M_\Delta^2) + M_\Delta^2 F'(M_\Delta^2)}\;,
\end{equation}
Finally, imposing vanishing eight-quark--diquark Wilson coefficients at the hadronization boundary, $G_{8\Delta}(\Lambda_{\rm had}) = G_{8S\Delta}(\Lambda_{\rm had}) = 0$, immediately fixes the infrared diquark quartic couplings via Eqs.~\eqref{eq:match_G8D1}--\eqref{eq:match_G8SD1}:
\begin{equation}
\lambda_{\Delta,0} = \frac{3}{2}g_{\Delta,0}^2\;, \qquad \lambda_{3,0} = 8g_{\Delta,0}^2\;.
\label{eq:lambda_D_3_fixed}
\end{equation}
We can then trade $\lambda_{3,0}$ for $g_{\Delta,0}^2$ in Eq.~(\ref{mddet}).
This assumption means that the eight-quark diquark interactions are not important
above the hadronization scale, which may or may not be a reasonable one.
Once this assumption is made, 
the entire diquark sector reduces to a single free physical input: the vacuum diquark mass $M_{\Delta}^2$. There is a one-to-one correspondence between $M_{\Delta}^2$ and the effective Fierz ratio $G_D/G_S$, which follows
from Eq.~(\ref{gss})--(\ref{gdd}) and the above.
In Ref.~\cite{renne}, the authors extract the couplings $g_{\Delta}$,
$\lambda_3$, and $\lambda_{\Delta}$ as well as the diquark mass $M_{\Delta}$.
from their FRG calculations. Generally, these couplings are scheme and gauge-dependent. Their value for the diquark mass $M_{\Delta}$ is in the 580-620 MeV
range, approximately twice the constituent quark mass, in agreement
with lattice calculations~\cite{hess,china,bararev,japan}.

\section{Numerical results and discussion}

In Table~\ref{tab:meson_sector_msbar}, we present the matched 
$\overline{{\rm MS}}$ parameters, matching scales, and multi-quark Wilson coefficients in the meson sector for fixed vacuum inputs $f_\pi = 93~\text{MeV}$ and $m_\pi = 138~\text{MeV}$, varying the constituent quark mass $m_q \in \{300, 330\}~\text{MeV}$ and the $\sigma$ pole mass $m_\sigma \in \{450, 500, 550\}~\text{MeV}$. Because the on-shell pion residue condition $Z_\pi^{\os}(\Lambda_0) = 1$ depends solely on $m_q$, $m_\pi$, and $f_\pi$, both the reference scale $\Lambda_0 \approx 289.3\text{--}320.3~\text{MeV}$ and the hadronization scale 
$\Lambda_{\rm had} \approx 540.1\text{--}544.4~\text{MeV}$ (alongside the equivalent three-dimensional cutoff scale $\Lambda_{3d} \approx 616.9\text{--}647.4~\text{MeV}$) remain independent of $m_\sigma$. In the broken chiral phase, $\overline{{\rm MS}}$ dimensional regularization 
removes the quadratic quark divergence, leaving a negative scalar mass parameter $m_0^2 < 0$ that reflects spontaneous chiral symmetry breaking. Through the matching relations $G_S^ = g_0^2/(2m_0^2)$ and $m_{\text{0}} = h_0 g_0 / m_0^2$, both the four-quark coupling and the scheme-dependent current quark mass inherit this negative sign as a direct consequence of the $\overline{\text{MS}}$ subtraction scheme, while all physical observables remain scheme-invariant. Increasing $m_\sigma$ increases the quartic self-coupling $\lambda_0$ and makes $m_0^2$ more negative, driving the eight-quark Wilson coefficient $G_8$ from positive values at $m_\sigma = 450~\text{MeV}$ toward small or slightly negative values at $m_\sigma = 550~\text{MeV}$ as $\lambda_0$ approaches the dynamically generated quark-box value $6g_0^2$.

Table~\ref{tab:diquark_sector_msbar} summarizes the matched $\overline{\text{MS}}$ parameters and four-quark Wilson coefficient $G_D$ in the scalar diquark sector for bound diquark pole masses $M_\Delta < 2m_q$, evaluated at the meson-sector hadronization scale $\Lambda_{\rm had}$ under the boundary condition of vanishing eight-quark--diquark contact operators ($G_{8\Delta}(\Lambda_{\rm had}) = G_{8S\Delta}(\Lambda_{\rm had}) = 0$). Because diquarks do not condense in the vacuum, $m_{\Delta,0}^2 > 0$ and $G_D = g_{\Delta,0}^2/(4m_{\Delta,0}^2) > 0$ remain strictly positive across all parameter sets. As $M_\Delta$ increases toward the two-quark continuum threshold $2m_q$, threshold enhancement in the derivative of the diquark self-energy suppresses the Yukawa coupling $g_{\Delta,0}$ and the dynamically fixed quartic couplings ($\lambda_{\Delta,0} = \frac{3}{2}g_{\Delta,0}^2$ and $\lambda_{3,0} = 8g_{\Delta,0}^2$), while increasing $m_{\Delta,0}^2$. Consequently, $G_D$ and the magnitude ratio $|G_D| / |G_S|$ decrease monotonically with $M_\Delta$, dropping from $|G_D| / |G_S| \approx 0.19\text{--}0.21$ at $M_\Delta = 500~\text{MeV}$ down to $0.065$ at the $M_\Delta = 600~\text{MeV}$ benchmark and $0.021$ near threshold at $M_\Delta = 650~\text{MeV}$.

\begin{table*}[htb]
\centering
\caption{Exact matched $\overline{\text{MS}}$ parameters at $\Lambda_0 = m_q \exp\{-\frac{1}{2}[F(m_\pi^2) + m_\pi^2 F'(m_\pi^2)]\}$, hadronization scale $\Lambda_{\rm had}$, three-momentum compositeness scale $\Lambda_{3d}$, and multi-quark Wilson coefficients in the meson sector for fixed vacuum inputs $f_\pi = 93~\text{MeV}$ and $m_\pi = 138~\text{MeV}$.}
\label{tab:meson_sector_msbar}
\begin{tabular}{ccccccccccc}
\toprule
$m_q$ & $m_\sigma$ & $\Lambda_0$ & $\Lambda_{\rm had}$ & $\Lambda_{3d}$ & $g_0$ & $m_0^2$ & $\lambda_0$ & $G_S$ & $G_8$ & $m_{\text{0}}$ \\
$[\text{MeV}]$ & $[\text{MeV}]$ & $[\text{MeV}]$ & $[\text{MeV}]$ & $[\text{MeV}]$ & & $[10^5~\text{MeV}^2]$ & & $[\text{GeV}^{-2}]$ & $[10^5~\text{GeV}^{-8}]$ & $[\text{MeV}]$ \\
\midrule
300 & 450 & 289.27 & 544.39 & 639.67 & 3.2258 & $-0.990$ & 82.27  & $-52.56$ & $-9.32$ & $-59.40$ \\
300 & 500 & 289.27 & 544.39 & 639.67 & 3.2258 & $-1.229$ & 98.82  & $-42.35$ & $-7.21$ & $-47.86$ \\
300 & 550 & 289.27 & 544.39 & 639.67 & 3.2258 & $-1.430$ & 112.77 & $-36.40$ & $-5.44$ & $-41.13$ \\
300 & 600 & 289.27 & 544.39 & 639.67 & 3.2258 & $-1.509$ & 118.26 & $-34.48$ & $-4.86$ & $-38.97$ \\
\midrule
330 & 450 & 320.27 & 540.09 & 608.59 & 3.5484 & $-1.090$ & 89.18  & $-57.78$ & $-6.39$ & $-59.34$ \\
330 & 500 & 320.27 & 540.09 & 608.59 & 3.5484 & $-1.366$ & 108.37 & $-46.08$ & $-6.22$ & $-47.33$ \\
330 & 550 & 320.27 & 540.09 & 608.59 & 3.5484 & $-1.625$ & 126.29 & $-38.75$ & $-4.81$ & $-39.80$ \\
330 & 600 & 320.27 & 540.09 & 608.59 & 3.5484 & $-1.832$ & 140.70 & $-34.36$ & $-3.82$ & $-35.29$ \\
\bottomrule
\end{tabular}
\end{table*}

\begin{table*}[htb]
\centering
\caption{Exact matched $\overline{\text{MS}}$ diquark parameters at $\Lambda_0$ and four-quark diquark Wilson coefficients $G_D$ at $\Lambda_{\rm had}$ under minimal compositeness ($Z_\pi(\Lambda_{\rm had}) = Z_\Delta(\Lambda_{\rm had}) = 0$ and $G_{8\Delta}(\Lambda_{\rm had}) = G_{8S\Delta}(\Lambda_{\rm had}) = 0$) for $f_\pi = 93~\text{MeV}$, $m_\pi = 138~\text{MeV}$, and $m_\sigma = 500~\text{MeV}$.}
\label{tab:diquark_sector_msbar}
\begin{tabular}{ccccccccc}
\toprule
$m_q$ & $M_\Delta$ & $\Lambda_{\rm had}$ & $g_{\Delta,0}$ & $m_{\Delta,0}^2$ & $\lambda_{\Delta,0}$ & $\lambda_{3,0}$ & $G_D$ & $|G_D| / |G_S|$ \\
$[\text{MeV}]$ & $[\text{MeV}]$ & $[\text{MeV}]$ & & $[10^5~\text{MeV}^2]$ & & & $[\text{GeV}^{-2}]$ & \\
\midrule
300 & 500 & 544.39 & 3.614 & $+1.447$ & 19.59 & 104.46 & $+22.55$ & 0.533 \\
300 & 550 & 544.39 & 3.014 & $+2.248$ & 13.63 & 72.67  & $+10.10$ & 0.239 \\
\midrule
330 & 500 & 540.09 & 4.196 & $+1.001$ & 26.41 & 140.85 & $+43.97$ & 0.954 \\
330 & 550 & 540.09 & 3.744 & $+1.818$ & 21.02 & 112.12 & $+19.28$ & 0.418 \\
330 & 600 & 540.09 & 3.160 & $+2.689$ & 14.98 & 79.91  & $+9.29$  & 0.202 \\
330 & 650 & 540.09 & 2.021 & $+3.798$ & 6.12  & 32.66  & $+2.69$  & 0.058 \\
\bottomrule
\end{tabular}
\end{table*}

An advantage of  matching the NJL-EFT onto the QMD model is that it
directly solves the ultraviolet cutoff problem of the conventional NJL model
at finite density that we discussed in the introduction.
While the authors of Ref.~\cite{gholami} addressed the problem by adding a
$\mu$-dependent counterterm, it is being cured directly by the construction of the
QMD Lagrangian. Although the mesons are not propagating fields at the
hadronization scale, nonzero wave-function renormalization factors are generated
below this scale by quark loops.
In the renormalizable QMD action, the chemical potentials enter strictly through the covariant derivatives, in accordance with global baryon number conservation.
In the case of diquarks, which carry $B={2\over3}$, the partial derivative
is replaced by a covariant derivative
\begin{eqnarray}
D_{\mu}\Delta^a&=&\partial_{\mu}-2i\mu\delta_{\mu0}\;,    
\end{eqnarray}
where $\mu={1\over3}\mu_B$ is the common quark chemical 
potential.~\footnote{Similarly, if the
isospin chemical potential $\mu_I=\mu_u-\mu_d$ is nonzero, it will automatically appear in the covariant derivative of the charged pions.}
In the QMD at finite density, the $\mu$-dependent
divergence from the quark determinant is now being absorbed by field
renormalization of a tree-level term $-4\mu^2\Delta_0^2$
in the thermodynamic potential that comes from the covariant derivative.
In Refs.~\cite{us,us2}, it was shown that the condensate is well-behaved at 
and that the speed of sound approaches the conformal limit $c_s={1\over\sqrt{3}}$.


\section*{Acknowledgements}
The author thanks the Niels Bohr International Academy for kind 
hospitality where large parts of this work was carried out.

\bibliographystyle{apsrmp4-2}

\bibliographystyle{apsrmp4-2}

\end{document}